\documentclass[
10pt,
footinbib,
superscriptaddress,
twocolumn,
amsmath,amssymb,
aps,
prl
]{revtex4-2}

\usepackage{graphicx}
\usepackage{xcolor}
\usepackage[hidelinks]{hyperref}
\usepackage{float}
\usepackage{comment}
\usepackage{subcaption}
\usepackage{amsfonts}

\DeclareMathOperator{\Var}{Var}

\newcommand{\I}{\mathcal I}
\newcommand{\E}{\mathbb E}

\begin{document}

\newpage
\twocolumngrid

\title{Disorder-Induced Persistence in Reciprocal Heterogeneous Spreading Processes}
\author{Saverio Palazzi}
\affiliation{Laboratoire Matière et Systèmes Complexes (MSC), Université Paris Cité \& CNRS (UMR 7057), 75013 Paris, France}
\author{Simon Coste}
\affiliation{Laboratoire de Probabilités, Statistique et Modélisation (LPSM), Université Paris Cité \& CNRS (UMR 8001), 75013 Paris, France}
\author{Ada Altieri}
\affiliation{Laboratoire Matière et Systèmes Complexes (MSC), Université Paris Cité \& CNRS (UMR 7057), 75013 Paris, France}

\date{\today}

\begin{abstract}
Rare, strong contacts can determine whether an epidemic persists or dies out. By combining random matrix theory and disordered-systems methods, we study a high-dimensional susceptible-infected-susceptible model with broadly distributed and symmetric transmission rates. We show that the interplay between heterogeneity and symmetry localizes epidemic activity onto strongly coupled pairs, sustaining endemic states even below the homogeneous threshold. We further derive a dynamical mean-field theory that accounts for the feedback generated by reciprocal contacts, providing an analytical description of the stationary infected distribution.
\end{abstract}
\maketitle

\newpage
\twocolumngrid

Spreading phenomena arise in a wide range of interacting systems, from epidemic transmission and information diffusion to contagion processes in economic and financial networks. Although their microscopic rules differ, these systems often raise a central question: how do local interactions combine to determine whether activity dies out, persists, or becomes concentrated on a small subset of the system? In realistic populations, such outcomes can depend not only on typical interaction strengths but also on rare, exceptionally strong links. Understanding the role of such interactions is an important problem at the interface of statistical physics and the theory of complex systems.

In epidemiology, the interplay between infection and recovery has long been studied through compartmental models since the pioneering work of Kermack and McKendrick~\cite{kermack1927contribution}. Among these, the susceptible-infected-susceptible (SIS) model offers a versatile framework for recurrent infections, exhibiting a transition between disease-free and endemic states. In the simplest case, known as the well-mixed approximation, this threshold is governed solely by the basic reproduction number $R_0$, the ratio between the typical infection rate and recovery rate. When interactions vary from pair to pair, however, whether an epidemic persists depends on the full pattern of contacts between individuals~\cite{lajmanovich1976deterministic, pastor2015epidemic, valdano2015analytical}.

In real-world settings, such as hospitals and schools, empirical contact data reveal that interaction durations span several orders of magnitude~\cite{cattuto2010dynamics,vanhems2013estimating,fournet2014contact,genois2018can}. This exponential-tailed structure naturally raises a key modelling question: \emph{to what extent can rare, strong contacts sustain epidemic activity beyond the homogeneous threshold?}

Moreover, physical contacts are inherently \emph{symmetric}: if individual $k$ is exposed to $j$ for a given duration, $j$ is equally exposed to $k$. This reciprocity --- absent in models with directed or independent couplings~\cite{muller2025epidemic, metz2025dynamical, azaele2024generalized} --- imposes a structural constraint with non-trivial consequences for both the epidemic threshold and the stationary infection distribution.

Modelling these features calls for tools from statistical physics. A rich body of work has established how network topology controls epidemic spreading, particularly through the development of heterogeneous and mean-field approaches \cite{pastor2015epidemic, pastor2001epidemic, van2008virus, castellano2010thresholds, ferreira2012epidemic}. These previous works show how degree heterogeneity and the spectral properties of contact networks shape epidemic thresholds and stationary prevalence. More specifically, the interplay between localized activity around highly connected nodes and collective activation of the network core has been investigated in detail \cite{goltsev2012localization, castellano2012competing,ferreira2016collective}. A related line of research has analysed how heterogeneous connectivity and mobility between subpopulations control epidemic invasion in metapopulation systems~\cite{colizza2007invasion, colizza2008epidemic}. Nevertheless, these approaches typically formulate the dynamics in terms of an underlying network topology, whose structural properties are specified or statistically characterized in advance.

Here, we propose a complementary and, in a sense, orthogonal approach, rooted in the statistical physics of disordered systems and random matrices, which have found applications across a broad range of complex systems, ranging from evolutionary game theory and adaptive dynamics \cite{ smith1974theory,opper1992phase, metz1995adaptive, dieckmann1996dynamical,galla2013complex} to ecological communities \cite{azaele2016statistical, allesina2026one, 
cui2021diverse, hatton2024, altieri2025unveiling, dinelli2026random}.
Notably, the analysis of high-dimensional random Lotka--Volterra models has allowed to uncover multiple attractor regimes, glassy-like phases, and non-trivial chaotic dynamics \cite{bunin2017ecological, biroli2018marginally, roy2019, galla2018dynamically, altieri2021properties}. 
This approach has recently been extended to sparse, non-reciprocal dynamics, including the SIS model~\cite{neri2016eigenvalue,metz2025dynamical,muller2025epidemic,patil2026dynamical}. Here, we treat the transmission matrix as a random ensemble with empirically motivated 
statistics rather than a fixed contact structure, providing a unified framework for epidemic thresholds, spectral localization, and stationary infection patterns 
beyond the regime where conventional Gaussian approximations and spectral universality apply.

Notably, we show that increasing disorder in the transmission matrix drives a crossover from a collective, Wigner-like regime to one dominated by \emph{rare}, strong interactions and localized eigenmodes \cite{metz2010localization,silva2022analytic}. Remarkably, these disordered interactions can sustain endemic states even when the corresponding homogeneous model predicts disease extinction. Exploiting the underlying Lyapunov structure, we establish convergence to the attracting stationary state and characterize the associated relaxation dynamics. Beyond identifying the epidemic threshold, we develop a non-Gaussian Dynamical Mean-Field Theory (DMFT) that incorporates the feedback generated by reciprocal interactions, providing a self-consistent description of stationary infection distributions.

\begin{figure}[h]
    \centering
    \includegraphics[scale=0.94]{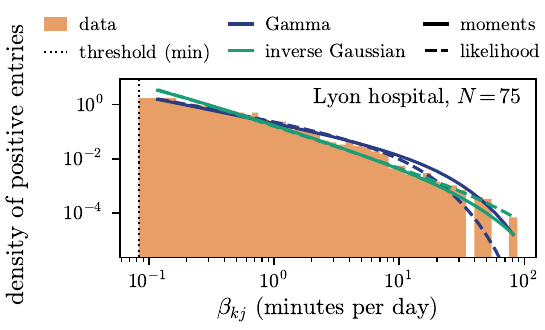}
 \caption{Contact-time distributions data fit for a hospital in Lyon. Each entry $\beta_{kj}$ is the total face-to-face contact time between individuals 
$k$ and $j$ per day of observation, a proxy for the transmission rate. Orange: histogram of positive entries. Dotted line: detection threshold. 
Solid (dashed) curves: Gamma and inverse Gaussian fits from moment matching  (maximum likelihood), for positive entries above the threshold. The comparison of the distribution with data fixes $\kappa=\mu^2/\sigma^2$. See Supplemental Material for more details.}
    \label{fig:data_fit}
\end{figure}

We consider $N$ individuals, either susceptible or infected, with probabilities $S_k+I_k=1$. At variance with models on directed, non-reciprocal couplings~\cite{muller2025epidemic,metz2025dynamical} or heterogeneous recovery rates~\cite{di2024limited}, here an infected individual $j$ transmits the infection to a susceptible individual $k$ through symmetric random rates $\beta_{kj} = \beta_{jk} \ge 0$ (assuming homogeneous infectiousness), while recovery occurs at a uniform rate $\gamma > 0$. This choice allows us to isolate the role of disorder in reciprocal pairwise interactions.

At the single-site level, the stochastic SIS dynamics can be approximated by the standard quenched mean-field (QMF) (or individual-based mean-field) equations for the infection probabilities $I_k(t)$:
\begin{equation}
\dot I_k=(1-I_k)\sum_{j\ne k}\beta_{kj}I_j-\gamma I_k \ ,
\label{eq:model}
\end{equation}
obtained from the exact evolution of the infection probabilities by neglecting dynamical correlations between individuals  \cite{van2008virus, pastor2015epidemic}. Although a mean-field closure, the QMF model provides a standard starting point to analyze how the transmission matrix $\beta$ governs stationary epidemic states. The stationary solutions satisfy the self-consistent relation
\begin{equation}
I_k^*=\I(w_k),\qquad \I(w)=\frac{w}{\gamma+w},\quad w_k=\sum_{j\ne k}\beta_{kj}I_j^*\label{eq:map}
\end{equation}
where $w_k$ is the local infection field.

For symmetric $\beta$ ($\beta_{kj}=\beta_{jk}$, with $\beta_{kk}=0$), reflecting reciprocal face-to-face contacts, the function
{\small{\begin{equation}\label{eq:lyapunov}
    \mathcal{L}(\{I_k\})=\mathcal{L}_0-\frac12\sum_{k,j=1}^N\beta_{kj}I_kI_j-\sum_{k=1}^N\gamma\bigl[I_k+\ln(1-I_k)\bigr]\,,
\end{equation}}}
with $\mathcal{L}_0$ a constant, acts as a global Lyapunov function ($\dot{\mathcal{L}} \le 0$). Together with Perron--Frobenius arguments for irreducible non-negative $\beta$, this guarantees exponential convergence to a unique stable stationary state, which is non-zero if and only if $\lambda_{\max}(\beta)>\gamma$ \cite{lajmanovich1976deterministic,altiericostepalazzi_rmt}.

Rather than fixing a specific network topology, we treat the entries of $\beta$ as random variables with the scaling
\begin{align}\label{eq:scaling}
&\E[\beta_{kj}]=\mu/N &&\Var[\beta_{kj}]=\sigma^2/N,
\end{align}
where $\mu$ and $\sigma$ are fixed as $N\to\infty$,\footnote{Unless stated otherwise, limits are taken as $N\to\infty$ at fixed $\mu$ and $\sigma$; $f\simeq g$ means $f/g\to1$, $f=\mathcal{O}(g)$ means that $f/g$ remains bounded and nonzero, and $\overset{\mathrm{d}}{=}$ denotes equality in distribution.} and $\E$ denotes the average over the independent random interaction coefficients up to the symmetry constraint $\beta_{kj}=\beta_{jk}$. Defining $\kappa \equiv \mu^2/\sigma^2$, the number of appreciable contacts per individual scales as $\mathcal{O}(\kappa)$: for $\kappa \gg 1$ ($\sigma \ll \mu$) a large number, $\mathcal{O}(\kappa)$, of the links of each individual contribute, yielding a Wigner-like bulk spectrum \cite{potters2020first}, whereas for finite $\kappa$ (of order one or below) only a few strong links per individual matter. We will refer to the latter scenario as the \emph{rare-contact regime}, where the bulk deviates from the semicircle law as in \cite{jung2018levy}, and $\lambda_{\max}$ becomes non-self-averaging --- namely, its sample-to-sample fluctuations remain of order one as $N \to \infty$, so a single disorder realization is no longer representative of the average. To model the random transmission matrix, we draw on empirical contact-duration data from hospitals, schools, offices, and universities \cite{vanhems2013estimating,genois2018can,fournet2014contact,sapiezynski2019interaction} (see for instance Fig. \ref{fig:data_fit}), consistent with literature showing that contact durations are broadly distributed~\cite{genois2018can,vanhems2013estimating}. See Supplemental Material (SM) for more details. Because Gamma and inverse Gaussian distributions provide reasonable fits to these data, we adopt them here as illustrative examples rather than a definitive modelling choice; our analytical framework applies to any distribution with the same scaling as \eqref{eq:scaling}, provided that the limit in Eq.~\eqref{eq:couplings_strength} exists.

\begin{figure}[h]
    \centering
    \includegraphics[scale=0.90]{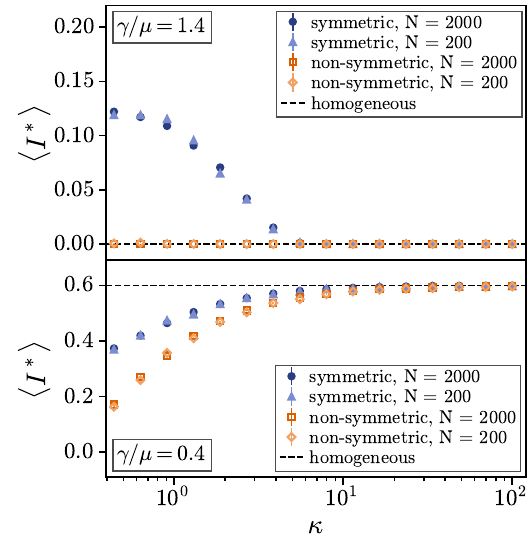}
    \caption{ Mean stationary infected probability $\langle I^*\rangle$ versus $\kappa$, for instances of the homogeneous disease-free regime $\gamma/\mu=1.4$ (top) and endemic regime $\gamma/\mu=0.4$ (bottom), with symmetric (blue) and non-symmetric (orange) Gamma infection rates, $\mu=1$, $N=200,\,2000$. Points: mean over 50 disorder realizations. Dashed: homogeneous model. The rare-contact regime corresponds to small $\kappa$, where the symmetric and non-symmetric cases differ.
    }
    \label{fig:disorder_effect}
\end{figure}

The epidemic threshold for a given instance of the disordered matrix, $\gamma_c = \lambda_{\max}(\beta)$, is set by the spectral radius of the matrix itself, which exceeds the sample-average row sum whose value fluctuates closely around $\mu$. When $\gamma < \mu$, we thus have $\gamma < \lambda_{\max}$ for most disorder realizations, thus the endemic state exists for any $\sigma > 0$. The nontrivial window is:
\begin{equation}\label{eq:window}
    \mu \,<\, \gamma \,<\, \lambda_{\max}(\beta) \ ,
\end{equation}
where the homogeneous model predicts extinction ($R_0 = \mu/\gamma < 1$) but the disordered QMF model allows for a self-sustained endemic state (see Fig.~\ref{fig:disorder_effect}), which we refer to as a \emph{disorder-induced persistent regime}.

The width of window \eqref{eq:window} depends on $\lambda_{\max}$, which is controlled by the disorder and can be predicted by tools from Random Matrix Theory (RMT). Rigorous predictions are only available for the bulk spectrum \cite{jung2018levy}, or for $\lambda_{\max}$ but in adjacent models \cite{ganguly2024spectral}.  

In the regime where $\kappa \gg 1$, all the entries of the matrix are shifted by $\mu/N$, but the randomness-induced noise $\sigma$ is negligible with respect to $\mu$. In this case, Baik--Ben Arous--Péché (BBP) theory applies: the spectrum is self-averaging and $\lambda_{\max}$ is close to $\mu + \sigma^2 / \mu = \mu(1+\kappa^{-1})$, with sample-to-sample fluctuations of order $N^{-1/2}$~\cite{edwards1976eigenvalue, baik2005phase}. We recover this result through a diagrammatic expansion of the resolvent (see Appendix and SM), which also includes the contribution of the higher cumulants. Hence, in this regime, the nontrivial window has a negligible relative width $\kappa^{-1}$.

In the rare contact regime of small $\kappa$, the quantity $\lambda_{\max}$ is no longer self-averaging: we prove in the SM that $\lambda_{\max}$ is rather driven by the largest entry in the matrix, $s_N = \max_{k<j}\beta_{kj}$, a random quantity with $s_N\simeq a\ln N$, where $a$ is a distribution-dependent constant, and Gumbel fluctuations.

\begin{figure}[t]
\centering
\includegraphics[scale=1.1]{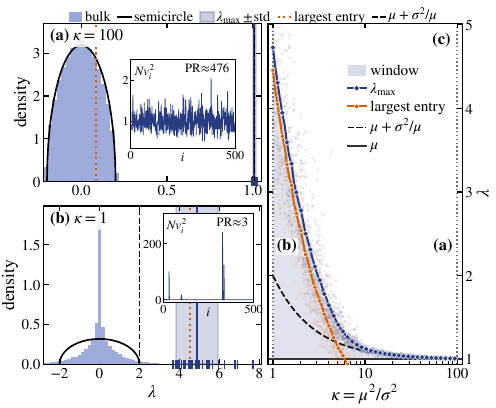}
\caption{(Left) Spectrum of the symmetric $N=500$ Gamma ensemble at $\kappa=100$ (top) and $\kappa=1$ (bottom) and fixed $\mu=1$. Soft blue: bulk eigenvalues; black: Wigner semicircle of radius $2\sigma$; blue: $\lambda_{\max}$ (band: mean $\pm$ std; ticks: single matrices); orange dotted: mean largest entry; dashed: BBP $\mu+\sigma^2/\mu$. Insets show a typical leading eigenvector with its participation ratio ($\mathrm{PR}$), delocalized in the Wigner regime, localized in the rare contact regime. (Right) Crossover between the two regimes: (a) for large $\kappa$, $\lambda_{\max}$ (blue) is predicted by the BBP dashed line; (b) for small $\kappa$, it is predicted by the largest entry (orange).}
\label{fig:spectrum}
\end{figure}

Fig. \ref{fig:spectrum} illustrates this behavior. Importantly, it is non-universal, in that the constant $a$ and the fluctuations depend on the distribution of the entries through more than $\mu$ and $\sigma$. 
For example, we compute in the SM that with Gamma distributions, $a = \sigma^2/\mu$, while for inverse Gaussian distributions, $a = 2\sigma^2 / \mu$.

The phenomenology of our framework contrasts sharply with that of non-reciprocal models, where matrix asymmetry suppresses spectral broadening despite the presence of noise. Even in the rare-contact regime, the leading eigenvalue $\lambda_{\max}$ tends to align with the mean row sum $\mu$ (see, e.g., \cite{bordenave2023detection}), causing the nontrivial window \eqref{eq:window} to vanish as $N\to\infty$.

Beyond the threshold, we aim to characterize the full stationary distribution of infection probabilities $\{I_k^*\}$. 
The analogy with ecological models is becoming more apparent: written for the susceptible probabilities $S_k = 1 - I_k$, Eq.~\eqref{eq:model} resembles a generalised Lotka--Volterra (gLV) system with a constant immigration flux $\gamma$. This flux acts as a large restoring force that suppresses the chaotic and multiple attractor regimes that arise in the disordered gLV model~\cite{altieri2021properties, roy2019,ros2023generalized,patro-goyal2025}, thus guaranteeing a unique globally stable fixed point for any disorder realization.

The stationary distribution of $\{I_k^*\}$ is therefore a well-defined object, and the DMFT developed below provides its analytical characterisation.

\begin{figure*}[t]
\centering
\includegraphics[width=\textwidth]{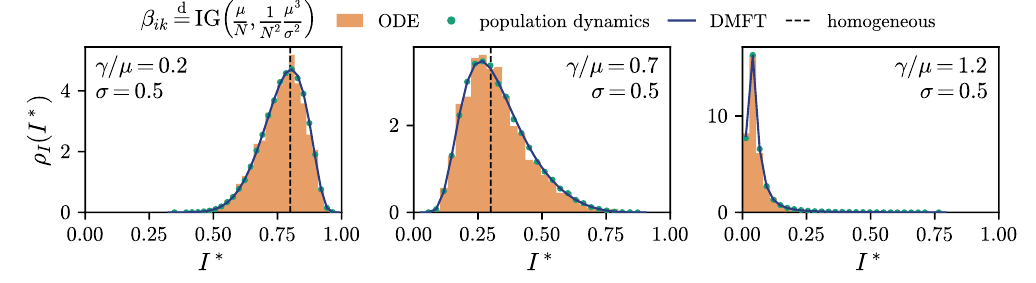}
\caption{Distribution $\rho_I(I^*)$ of the stationary infected probabilities, for $\gamma/\mu=0.2,0.7,1.2$ (left to right), $\mu=1$, $\sigma=0.5$, and Inverse Gaussian interaction coefficients (parameterized by mean and shape). Orange: stationary state of Eq.~\eqref{eq:model} at $N=2000$; green: population dynamics with the symmetry shift; blue: Fourier-space solver of the same DMFT closure. Dashed: homogeneous value $1-\gamma/\mu$.}
\label{fig:{DMFT_prediction}}
\end{figure*}

The fixed-point equation \eqref{eq:map} is exact for each $k$ individually, but  has no closed form: $I_k^*$ depends on all neighbors $I_j^*$, 
which in turn depend on $I_k^*$. The simplest approximation is to treat the $I_j^*$ of the neighbors as independent draws from the stationary law, uncorrelated with $\beta_{kj}$. This \emph{independent-neighbor approximation} is exact as $N\to\infty$ for non-symmetric $\beta$. For symmetric $\beta$ this assumption fails already at leading order: a neighbor $j$ linked to $k$ by a strong bond $\beta_{kj} = \beta_{jk}$ is more infected than average, because $k$ itself has been driving its infection. Ignoring this correlation and drawing neighbors independently is therefore not a mild approximation: it produces the wrong answer at leading order, indistinguishable from the non-symmetric case. In fact, for independent entries the term $\sum_j\beta_{kj}\beta_{jk}$ is $\mathcal{O}(N^{-1/2})$ and vanishes as $N\to\infty$, and so does the associated shift. For symmetric entries it becomes $\sum_j\beta_{kj}^2$, whose mean tends to $\sigma^2$, thus this term does not vanish. 

The correct treatment follows a cavity argument: remove individual $k$ and let the remaining $N-1$ individuals equilibrate with cavity fields $w_j' = \sum_{l \neq k} \beta_{jl} I_l'$. When $k$ is reinserted, the field on each neighbor $j$ shifts by $\beta_{jk} I_k^* = \beta_{kj} I_k^*$, because the \emph{same} bond transmits in both directions. The self-consistent equation for $k$ reads:
\begin{equation}
    w_k = \sum_j \beta_{kj}\, \I\!\left(w_j' + \beta_{kj} I_k^*\right).
    \label{eq:cavity}
\end{equation}
This shift is also established via a Martin-Siggia-Rose generating functional calculation (also referred to as DMFT~\cite{roy2019, altieri2020dynamical, cugliandolo2023recent, galla2018dynamically}) detailed in the SM.
The effect of all other individuals on a given one is captured by an effective field $w(t)$, which enters the single-individual equation:
\begin{equation}
    \dot{I}(t) = \bigl(1 - I(t)\bigr)\,w(t) - \gamma\, I(t) \ ,
    \label{eq:single_site}
\end{equation}
where $w_k = \sum_j \beta_{kj} I_j$ is the local infection pressure. For non-symmetric infection rates, $\beta_{kj}$ and $\beta_{jk}$ are 
independent, so $w$ is independent of the trajectory $I$. For symmetric ones, $w$ develops a dependence on $I$ itself: the bond that carries infection outward also carries the reaction back. 
It is precisely this feedback that the independent-neighbor approximation misses and that Eq.~\eqref{eq:cavity} captures.

At the fixed point, the self-consistent condition further simplifies, leading to the following expression for the cumulant generating function $\Phi(z\,|\,I^*) = \ln\langle e^{izw^*}\rangle$ for the stationary field: 
\begin{equation}
    \Phi(z\,|\,I^*) = \int_0^\infty \nu(\mathrm{d}\alpha)\,
    \Bigl\langle e^{\,iz\alpha\, \I(w'+\alpha I^*)} 
    - 1\Bigr\rangle_{w'},
    \label{eq:dmft}
\end{equation}
where we defined the intensity of the Poisson point process associated with the entries $\beta_{kj}$ as 
 \begin{equation}
\nu(\mathrm{d}\alpha)=\lim_{N\to\infty}N\,\mathbb{P}\bigl(\beta_{kj}\in\mathrm{d}\alpha\bigr)\,,\qquad \alpha>0. 
  \label{eq:couplings_strength}
\end{equation}
This measure is associated with the limiting distribution of the total infection strength \(\sum_j\beta_{kj}\); it is in general infinite. For example, for Gamma-distributed entries, we compute in the SM that $\nu(\mathrm{d}\alpha) = \kappa\,\alpha^{-1}e^{-\alpha\mu/\sigma^2}\,\mathrm{d}\alpha$, illustrating the fact that most of the contacts are very small. 

 Eq.~\eqref{eq:dmft} depends on the infection rate law only through the measure $\nu$, and thus holds for any distribution of non-negative transmission rates with finite mean and variance. By setting $\alpha I^* \to 0$, we immediately recover the non-symmetric theory of Ref.~\cite{azaele2024generalized}; dropping higher cumulants of $\nu$, instead, misses the rare, strong coefficients that dominate when $\kappa$ is small. Thus, the non-Gaussian structure of $\nu$, together with the symmetry, is what characterizes the behavior in the small $\kappa$ regime shown in Fig. \ref{fig:disorder_effect} (upper panel).

Eq. \eqref{eq:cavity} is solved numerically by population dynamics \cite{mezard1987spin, mezard2001bethe}: we iterate Eq. \eqref{eq:cavity} on a pool of fields $\{w_i\}$, with $10^3$ bonds per update drawn from the law of a single entry of $\beta$ (details in the SM). Away from the critical point the algorithm converges quickly and gives both the mean prevalence and the full shape of the infection distribution, in quantitative agreement with the numerical integration of Eq. \eqref{eq:model} at $N = 2000$ (Fig. \ref{fig:{DMFT_prediction}}).

In summary, we have proposed a heterogeneous high-dimensional SIS model with symmetric infection rates, motivated by empirical contact data from hospital or school networks. 
The data suggest that real systems are in the \emph{rare-contact regime}, where standard approaches relying on Gaussian approximations and self-averaging properties typically fail. 

Three main results emerge from our analytical and numerical analysis. First, the epidemic threshold exhibits two different regimes depending on the disorder. At weak disorder, it turns out to be self-averaging and is predicted by a BBP-type diagrammatic correction. The convergence to the fixed point is a collective process with a single relaxation parameter. At larger disorder, $\gamma_c=\lambda_\text{max}(\beta)$ is regulated by a few strongly interacting pairs. Then, the convergence rate develops additional minima each associated with a localized eigenvector. 
Second, the physical symmetry constraint in the transmission rates contributes to further enlarging the endemic window. Finally, we have derived a closed DMFT formalism for the full stationary distributions (of susceptible and infected individuals), beyond the non-Gaussian asymmetric framework of \cite{azaele2024generalized}. The resulting correction includes all the cumulants of the transmission rates.

Our approach opens several research directions. Within the epidemiological setting, recovery rates can be made random~\cite{di2024limited}, and the transmission matrix can acquire a block structure reflecting class-dependent contact patterns among nurses, doctors, patients, and administrative staff~\cite{vanhems2013estimating}. The same modelling choice extends beyond hospital settings: airport hubs, schools, and care facilities all exhibit heterogeneous, approximately symmetric contact structures where a small number of highly connected nodes drives the transmission. Another important extension is to incorporate environmental noise --- that is, temporal fluctuations in the transmission rates, thus relaxing the hypothesis of a \emph{quenched} disorder towards an \emph{annealed} variant. Near the epidemic threshold, temporal variability may substantially modify persistence and extinction, with outcomes depending on the amplitude and timescale of the fluctuations.
Beyond epidemiology, an analogous framework could be adapted to ecological metacommunities~\cite{garcia2024interactions,colizza2008epidemic, henderson2026fluctuating}, where coupled groups develop a spatial structure. In one and two spatial dimensions, the interplay between local disorder and spatial diffusion is expected to give rise to qualitatively new phenomena, including travelling waves, spatially localized activity, and dimension-dependent thresholds.

\section*{Acknowledgements}
The authors thank Maria Chiara Angelini, Romain Ducasse, Aljaz Godec, Nirbhay Patil, and Tommaso Rizzo for insightful discussions on this subject.
AA acknowledges financial support from the European Research Council (Grant No. 101220729 — ``Saphyr"). Views and opinions expressed are however those of the authors only and do not necessarily reflect those of the European Union or the European Research Council Executive Agency. Neither the European Union nor the granting authority can be held responsible for them.
This work has received support from the investment programme “France 2030” as part of the IdEx programme (ANR-18-IDEX-0001) implemented by Université Paris Cité, under which the inIdEx project ComplexCité is conducted.

\vspace{0.5cm}

\textbf{AI disclosure.} All ideas, analytical derivations, and conclusions presented in this work were developed by the authors. AI-assisted tools were used exclusively to refine the code used in generating some of the figures.

\bibliographystyle{apsrev4-2}
\bibliography{biblio}

\begin{thebibliography}{61}%
\makeatletter
\providecommand \@ifxundefined [1]{%
 \@ifx{#1\undefined}
}%
\providecommand \@ifnum [1]{%
 \ifnum #1\expandafter \@firstoftwo
 \else \expandafter \@secondoftwo
 \fi
}%
\providecommand \@ifx [1]{%
 \ifx #1\expandafter \@firstoftwo
 \else \expandafter \@secondoftwo
 \fi
}%
\providecommand \natexlab [1]{#1}%
\providecommand \enquote  [1]{``#1''}%
\providecommand \bibnamefont  [1]{#1}%
\providecommand \bibfnamefont [1]{#1}%
\providecommand \citenamefont [1]{#1}%
\providecommand \href@noop [0]{\@secondoftwo}%
\providecommand \href [0]{\begingroup \@sanitize@url \@href}%
\providecommand \@href[1]{\@@startlink{#1}\@@href}%
\providecommand \@@href[1]{\endgroup#1\@@endlink}%
\providecommand \@sanitize@url [0]{\catcode `\\12\catcode `\$12\catcode `\&12\catcode `\#12\catcode `\^12\catcode `\_12\catcode `\%12\relax}%
\providecommand \@@startlink[1]{}%
\providecommand \@@endlink[0]{}%
\providecommand \url  [0]{\begingroup\@sanitize@url \@url }%
\providecommand \@url [1]{\endgroup\@href {#1}{\urlprefix }}%
\providecommand \urlprefix  [0]{URL }%
\providecommand \Eprint [0]{\href }%
\providecommand \doibase [0]{https://doi.org/}%
\providecommand \selectlanguage [0]{\@gobble}%
\providecommand \bibinfo  [0]{\@secondoftwo}%
\providecommand \bibfield  [0]{\@secondoftwo}%
\providecommand \translation [1]{[#1]}%
\providecommand \BibitemOpen [0]{}%
\providecommand \bibitemStop [0]{}%
\providecommand \bibitemNoStop [0]{.\EOS\space}%
\providecommand \EOS [0]{\spacefactor3000\relax}%
\providecommand \BibitemShut  [1]{\csname bibitem#1\endcsname}%
\let\auto@bib@innerbib\@empty
\bibitem [{\citenamefont {Kermack}\ and\ \citenamefont {McKendrick}(1927)}]{kermack1927contribution}%
  \BibitemOpen
  \bibfield  {author} {\bibinfo {author} {\bibfnamefont {W.~O.}\ \bibnamefont {Kermack}}\ and\ \bibinfo {author} {\bibfnamefont {A.~G.}\ \bibnamefont {McKendrick}},\ }\href@noop {} {\bibfield  {journal} {\bibinfo  {journal} {Proceedings of the royal society of london. Series A, Containing papers of a mathematical and physical character}\ }\textbf {\bibinfo {volume} {115}},\ \bibinfo {pages} {700} (\bibinfo {year} {1927})}\BibitemShut {NoStop}%
\bibitem [{\citenamefont {Lajmanovich}\ and\ \citenamefont {Yorke}(1976)}]{lajmanovich1976deterministic}%
  \BibitemOpen
  \bibfield  {author} {\bibinfo {author} {\bibfnamefont {A.}~\bibnamefont {Lajmanovich}}\ and\ \bibinfo {author} {\bibfnamefont {J.~A.}\ \bibnamefont {Yorke}},\ }\href@noop {} {\bibfield  {journal} {\bibinfo  {journal} {Mathematical Biosciences}\ }\textbf {\bibinfo {volume} {28}},\ \bibinfo {pages} {221} (\bibinfo {year} {1976})}\BibitemShut {NoStop}%
\bibitem [{\citenamefont {Pastor-Satorras}\ \emph {et~al.}(2015)\citenamefont {Pastor-Satorras}, \citenamefont {Castellano}, \citenamefont {Van~Mieghem},\ and\ \citenamefont {Vespignani}}]{pastor2015epidemic}%
  \BibitemOpen
  \bibfield  {author} {\bibinfo {author} {\bibfnamefont {R.}~\bibnamefont {Pastor-Satorras}}, \bibinfo {author} {\bibfnamefont {C.}~\bibnamefont {Castellano}}, \bibinfo {author} {\bibfnamefont {P.}~\bibnamefont {Van~Mieghem}},\ and\ \bibinfo {author} {\bibfnamefont {A.}~\bibnamefont {Vespignani}},\ }\href@noop {} {\bibfield  {journal} {\bibinfo  {journal} {Reviews of modern physics}\ }\textbf {\bibinfo {volume} {87}},\ \bibinfo {pages} {925} (\bibinfo {year} {2015})}\BibitemShut {NoStop}%
\bibitem [{\citenamefont {Valdano}\ \emph {et~al.}(2015)\citenamefont {Valdano}, \citenamefont {Ferreri}, \citenamefont {Poletto},\ and\ \citenamefont {Colizza}}]{valdano2015analytical}%
  \BibitemOpen
  \bibfield  {author} {\bibinfo {author} {\bibfnamefont {E.}~\bibnamefont {Valdano}}, \bibinfo {author} {\bibfnamefont {L.}~\bibnamefont {Ferreri}}, \bibinfo {author} {\bibfnamefont {C.}~\bibnamefont {Poletto}},\ and\ \bibinfo {author} {\bibfnamefont {V.}~\bibnamefont {Colizza}},\ }\href@noop {} {\bibfield  {journal} {\bibinfo  {journal} {Physical Review X}\ }\textbf {\bibinfo {volume} {5}},\ \bibinfo {pages} {021005} (\bibinfo {year} {2015})}\BibitemShut {NoStop}%
\bibitem [{\citenamefont {Cattuto}\ \emph {et~al.}(2010)\citenamefont {Cattuto}, \citenamefont {Van~den Broeck}, \citenamefont {Barrat}, \citenamefont {Colizza}, \citenamefont {Pinton},\ and\ \citenamefont {Vespignani}}]{cattuto2010dynamics}%
  \BibitemOpen
  \bibfield  {author} {\bibinfo {author} {\bibfnamefont {C.}~\bibnamefont {Cattuto}}, \bibinfo {author} {\bibfnamefont {W.}~\bibnamefont {Van~den Broeck}}, \bibinfo {author} {\bibfnamefont {A.}~\bibnamefont {Barrat}}, \bibinfo {author} {\bibfnamefont {V.}~\bibnamefont {Colizza}}, \bibinfo {author} {\bibfnamefont {J.-F.}\ \bibnamefont {Pinton}},\ and\ \bibinfo {author} {\bibfnamefont {A.}~\bibnamefont {Vespignani}},\ }\href@noop {} {\bibfield  {journal} {\bibinfo  {journal} {PloS one}\ }\textbf {\bibinfo {volume} {5}},\ \bibinfo {pages} {e11596} (\bibinfo {year} {2010})}\BibitemShut {NoStop}%
\bibitem [{\citenamefont {Vanhems}\ \emph {et~al.}(2013)\citenamefont {Vanhems}, \citenamefont {Barrat}, \citenamefont {Cattuto}, \citenamefont {Pinton}, \citenamefont {Khanafer}, \citenamefont {R{\'e}gis}, \citenamefont {Kim}, \citenamefont {Comte},\ and\ \citenamefont {Voirin}}]{vanhems2013estimating}%
  \BibitemOpen
  \bibfield  {author} {\bibinfo {author} {\bibfnamefont {P.}~\bibnamefont {Vanhems}}, \bibinfo {author} {\bibfnamefont {A.}~\bibnamefont {Barrat}}, \bibinfo {author} {\bibfnamefont {C.}~\bibnamefont {Cattuto}}, \bibinfo {author} {\bibfnamefont {J.-F.}\ \bibnamefont {Pinton}}, \bibinfo {author} {\bibfnamefont {N.}~\bibnamefont {Khanafer}}, \bibinfo {author} {\bibfnamefont {C.}~\bibnamefont {R{\'e}gis}}, \bibinfo {author} {\bibfnamefont {B.-a.}\ \bibnamefont {Kim}}, \bibinfo {author} {\bibfnamefont {B.}~\bibnamefont {Comte}},\ and\ \bibinfo {author} {\bibfnamefont {N.}~\bibnamefont {Voirin}},\ }\href@noop {} {\bibfield  {journal} {\bibinfo  {journal} {PloS one}\ }\textbf {\bibinfo {volume} {8}},\ \bibinfo {pages} {e73970} (\bibinfo {year} {2013})}\BibitemShut {NoStop}%
\bibitem [{\citenamefont {Fournet}\ and\ \citenamefont {Barrat}(2014)}]{fournet2014contact}%
  \BibitemOpen
  \bibfield  {author} {\bibinfo {author} {\bibfnamefont {J.}~\bibnamefont {Fournet}}\ and\ \bibinfo {author} {\bibfnamefont {A.}~\bibnamefont {Barrat}},\ }\href@noop {} {\bibfield  {journal} {\bibinfo  {journal} {PloS one}\ }\textbf {\bibinfo {volume} {9}},\ \bibinfo {pages} {e107878} (\bibinfo {year} {2014})}\BibitemShut {NoStop}%
\bibitem [{\citenamefont {G{\'e}nois}\ and\ \citenamefont {Barrat}(2018)}]{genois2018can}%
  \BibitemOpen
  \bibfield  {author} {\bibinfo {author} {\bibfnamefont {M.}~\bibnamefont {G{\'e}nois}}\ and\ \bibinfo {author} {\bibfnamefont {A.}~\bibnamefont {Barrat}},\ }\href@noop {} {\bibinfo {title} {Can co-location be used as a proxy for face-to-face contacts? epj data sci 7 (1): 11}} (\bibinfo {year} {2018})\BibitemShut {NoStop}%
\bibitem [{\citenamefont {M{\"u}ller}\ and\ \citenamefont {Metz}(2025)}]{muller2025epidemic}%
  \BibitemOpen
  \bibfield  {author} {\bibinfo {author} {\bibfnamefont {V.~B.}\ \bibnamefont {M{\"u}ller}}\ and\ \bibinfo {author} {\bibfnamefont {F.~L.}\ \bibnamefont {Metz}},\ }\href@noop {} {\bibfield  {journal} {\bibinfo  {journal} {Physical Review E}\ }\textbf {\bibinfo {volume} {112}},\ \bibinfo {pages} {064303} (\bibinfo {year} {2025})}\BibitemShut {NoStop}%
\bibitem [{\citenamefont {Metz}(2025)}]{metz2025dynamical}%
  \BibitemOpen
  \bibfield  {author} {\bibinfo {author} {\bibfnamefont {F.~L.}\ \bibnamefont {Metz}},\ }\href@noop {} {\bibfield  {journal} {\bibinfo  {journal} {Physical Review Letters}\ }\textbf {\bibinfo {volume} {134}},\ \bibinfo {pages} {037401} (\bibinfo {year} {2025})}\BibitemShut {NoStop}%
\bibitem [{\citenamefont {Azaele}\ and\ \citenamefont {Maritan}(2024)}]{azaele2024generalized}%
  \BibitemOpen
  \bibfield  {author} {\bibinfo {author} {\bibfnamefont {S.}~\bibnamefont {Azaele}}\ and\ \bibinfo {author} {\bibfnamefont {A.}~\bibnamefont {Maritan}},\ }\href@noop {} {\bibfield  {journal} {\bibinfo  {journal} {Physical Review Letters}\ }\textbf {\bibinfo {volume} {133}},\ \bibinfo {pages} {127401} (\bibinfo {year} {2024})}\BibitemShut {NoStop}%
\bibitem [{\citenamefont {Pastor-Satorras}\ and\ \citenamefont {Vespignani}(2001)}]{pastor2001epidemic}%
  \BibitemOpen
  \bibfield  {author} {\bibinfo {author} {\bibfnamefont {R.}~\bibnamefont {Pastor-Satorras}}\ and\ \bibinfo {author} {\bibfnamefont {A.}~\bibnamefont {Vespignani}},\ }\href@noop {} {\bibfield  {journal} {\bibinfo  {journal} {Physical review letters}\ }\textbf {\bibinfo {volume} {86}},\ \bibinfo {pages} {3200} (\bibinfo {year} {2001})}\BibitemShut {NoStop}%
\bibitem [{\citenamefont {Van~Mieghem}\ \emph {et~al.}(2008)\citenamefont {Van~Mieghem}, \citenamefont {Omic},\ and\ \citenamefont {Kooij}}]{van2008virus}%
  \BibitemOpen
  \bibfield  {author} {\bibinfo {author} {\bibfnamefont {P.}~\bibnamefont {Van~Mieghem}}, \bibinfo {author} {\bibfnamefont {J.}~\bibnamefont {Omic}},\ and\ \bibinfo {author} {\bibfnamefont {R.}~\bibnamefont {Kooij}},\ }\href@noop {} {\bibfield  {journal} {\bibinfo  {journal} {IEEE/ACM Transactions On Networking}\ }\textbf {\bibinfo {volume} {17}},\ \bibinfo {pages} {1} (\bibinfo {year} {2008})}\BibitemShut {NoStop}%
\bibitem [{\citenamefont {Castellano}\ and\ \citenamefont {Pastor-Satorras}(2010)}]{castellano2010thresholds}%
  \BibitemOpen
  \bibfield  {author} {\bibinfo {author} {\bibfnamefont {C.}~\bibnamefont {Castellano}}\ and\ \bibinfo {author} {\bibfnamefont {R.}~\bibnamefont {Pastor-Satorras}},\ }\href@noop {} {\bibfield  {journal} {\bibinfo  {journal} {Physical review letters}\ }\textbf {\bibinfo {volume} {105}},\ \bibinfo {pages} {218701} (\bibinfo {year} {2010})}\BibitemShut {NoStop}%
\bibitem [{\citenamefont {Ferreira}\ \emph {et~al.}(2012)\citenamefont {Ferreira}, \citenamefont {Castellano},\ and\ \citenamefont {Pastor-Satorras}}]{ferreira2012epidemic}%
  \BibitemOpen
  \bibfield  {author} {\bibinfo {author} {\bibfnamefont {S.~C.}\ \bibnamefont {Ferreira}}, \bibinfo {author} {\bibfnamefont {C.}~\bibnamefont {Castellano}},\ and\ \bibinfo {author} {\bibfnamefont {R.}~\bibnamefont {Pastor-Satorras}},\ }\href@noop {} {\bibfield  {journal} {\bibinfo  {journal} {Physical Review E—Statistical, Nonlinear, and Soft Matter Physics}\ }\textbf {\bibinfo {volume} {86}},\ \bibinfo {pages} {041125} (\bibinfo {year} {2012})}\BibitemShut {NoStop}%
\bibitem [{\citenamefont {Goltsev}\ \emph {et~al.}(2012)\citenamefont {Goltsev}, \citenamefont {Dorogovtsev}, \citenamefont {Oliveira},\ and\ \citenamefont {Mendes}}]{goltsev2012localization}%
  \BibitemOpen
  \bibfield  {author} {\bibinfo {author} {\bibfnamefont {A.~V.}\ \bibnamefont {Goltsev}}, \bibinfo {author} {\bibfnamefont {S.~N.}\ \bibnamefont {Dorogovtsev}}, \bibinfo {author} {\bibfnamefont {J.~G.}\ \bibnamefont {Oliveira}},\ and\ \bibinfo {author} {\bibfnamefont {J.~F.}\ \bibnamefont {Mendes}},\ }\href@noop {} {\bibfield  {journal} {\bibinfo  {journal} {Physical review letters}\ }\textbf {\bibinfo {volume} {109}},\ \bibinfo {pages} {128702} (\bibinfo {year} {2012})}\BibitemShut {NoStop}%
\bibitem [{\citenamefont {Castellano}\ and\ \citenamefont {Pastor-Satorras}(2012)}]{castellano2012competing}%
  \BibitemOpen
  \bibfield  {author} {\bibinfo {author} {\bibfnamefont {C.}~\bibnamefont {Castellano}}\ and\ \bibinfo {author} {\bibfnamefont {R.}~\bibnamefont {Pastor-Satorras}},\ }\href@noop {} {\bibfield  {journal} {\bibinfo  {journal} {Scientific reports}\ }\textbf {\bibinfo {volume} {2}},\ \bibinfo {pages} {371} (\bibinfo {year} {2012})}\BibitemShut {NoStop}%
\bibitem [{\citenamefont {Ferreira}\ \emph {et~al.}(2016)\citenamefont {Ferreira}, \citenamefont {Sander},\ and\ \citenamefont {Pastor-Satorras}}]{ferreira2016collective}%
  \BibitemOpen
  \bibfield  {author} {\bibinfo {author} {\bibfnamefont {S.~C.}\ \bibnamefont {Ferreira}}, \bibinfo {author} {\bibfnamefont {R.~S.}\ \bibnamefont {Sander}},\ and\ \bibinfo {author} {\bibfnamefont {R.}~\bibnamefont {Pastor-Satorras}},\ }\href {https://doi.org/10.1103/PhysRevE.93.032314} {\bibfield  {journal} {\bibinfo  {journal} {Physical Review E}\ }\textbf {\bibinfo {volume} {93}},\ \bibinfo {pages} {032314} (\bibinfo {year} {2016})}\BibitemShut {NoStop}%
\bibitem [{\citenamefont {Colizza}\ and\ \citenamefont {Vespignani}(2007)}]{colizza2007invasion}%
  \BibitemOpen
  \bibfield  {author} {\bibinfo {author} {\bibfnamefont {V.}~\bibnamefont {Colizza}}\ and\ \bibinfo {author} {\bibfnamefont {A.}~\bibnamefont {Vespignani}},\ }\href@noop {} {\bibfield  {journal} {\bibinfo  {journal} {Physical review letters}\ }\textbf {\bibinfo {volume} {99}},\ \bibinfo {pages} {148701} (\bibinfo {year} {2007})}\BibitemShut {NoStop}%
\bibitem [{\citenamefont {Colizza}\ and\ \citenamefont {Vespignani}(2008)}]{colizza2008epidemic}%
  \BibitemOpen
  \bibfield  {author} {\bibinfo {author} {\bibfnamefont {V.}~\bibnamefont {Colizza}}\ and\ \bibinfo {author} {\bibfnamefont {A.}~\bibnamefont {Vespignani}},\ }\href@noop {} {\bibfield  {journal} {\bibinfo  {journal} {Journal of theoretical biology}\ }\textbf {\bibinfo {volume} {251}},\ \bibinfo {pages} {450} (\bibinfo {year} {2008})}\BibitemShut {NoStop}%
\bibitem [{\citenamefont {Smith}(1974)}]{smith1974theory}%
  \BibitemOpen
  \bibfield  {author} {\bibinfo {author} {\bibfnamefont {J.~M.}\ \bibnamefont {Smith}},\ }\href@noop {} {\bibfield  {journal} {\bibinfo  {journal} {Journal of theoretical biology}\ }\textbf {\bibinfo {volume} {47}},\ \bibinfo {pages} {209} (\bibinfo {year} {1974})}\BibitemShut {NoStop}%
\bibitem [{\citenamefont {Opper}\ and\ \citenamefont {Diederich}(1992)}]{opper1992phase}%
  \BibitemOpen
  \bibfield  {author} {\bibinfo {author} {\bibfnamefont {M.}~\bibnamefont {Opper}}\ and\ \bibinfo {author} {\bibfnamefont {S.}~\bibnamefont {Diederich}},\ }\href@noop {} {\bibfield  {journal} {\bibinfo  {journal} {Physical review letters}\ }\textbf {\bibinfo {volume} {69}},\ \bibinfo {pages} {1616} (\bibinfo {year} {1992})}\BibitemShut {NoStop}%
\bibitem [{\citenamefont {Metz}\ \emph {et~al.}(1995)\citenamefont {Metz}, \citenamefont {Geritz}, \citenamefont {Mesz{\'e}na}, \citenamefont {Jacobs},\ and\ \citenamefont {Van~Heerwaarden}}]{metz1995adaptive}%
  \BibitemOpen
  \bibfield  {author} {\bibinfo {author} {\bibfnamefont {J.~A.}\ \bibnamefont {Metz}}, \bibinfo {author} {\bibfnamefont {S.~A.}\ \bibnamefont {Geritz}}, \bibinfo {author} {\bibfnamefont {G.}~\bibnamefont {Mesz{\'e}na}}, \bibinfo {author} {\bibfnamefont {F.~J.}\ \bibnamefont {Jacobs}},\ and\ \bibinfo {author} {\bibfnamefont {J.~S.}\ \bibnamefont {Van~Heerwaarden}},\ }\href@noop {} {\emph {\bibinfo {title} {Adaptive dynamics: a geometrical study of the consequences of nearly faithful reproduction}}},\ \bibinfo {type} {IIASA Working Paper}\ \bibinfo {number} {WP-95-099}\ (\bibinfo  {institution} {International Institute for Applied Systems Analysis},\ \bibinfo {address} {Laxenburg, Austria},\ \bibinfo {year} {1995})\BibitemShut {NoStop}%
\bibitem [{\citenamefont {Dieckmann}\ and\ \citenamefont {Law}(1996)}]{dieckmann1996dynamical}%
  \BibitemOpen
  \bibfield  {author} {\bibinfo {author} {\bibfnamefont {U.}~\bibnamefont {Dieckmann}}\ and\ \bibinfo {author} {\bibfnamefont {R.}~\bibnamefont {Law}},\ }\href@noop {} {\bibfield  {journal} {\bibinfo  {journal} {Journal of mathematical biology}\ }\textbf {\bibinfo {volume} {34}},\ \bibinfo {pages} {579} (\bibinfo {year} {1996})}\BibitemShut {NoStop}%
\bibitem [{\citenamefont {Galla}\ and\ \citenamefont {Farmer}(2013)}]{galla2013complex}%
  \BibitemOpen
  \bibfield  {author} {\bibinfo {author} {\bibfnamefont {T.}~\bibnamefont {Galla}}\ and\ \bibinfo {author} {\bibfnamefont {J.~D.}\ \bibnamefont {Farmer}},\ }\href@noop {} {\bibfield  {journal} {\bibinfo  {journal} {Proceedings of the National Academy of Sciences}\ }\textbf {\bibinfo {volume} {110}},\ \bibinfo {pages} {1232} (\bibinfo {year} {2013})}\BibitemShut {NoStop}%
\bibitem [{\citenamefont {Azaele}\ \emph {et~al.}(2016)\citenamefont {Azaele}, \citenamefont {Suweis}, \citenamefont {Grilli}, \citenamefont {Volkov}, \citenamefont {Banavar},\ and\ \citenamefont {Maritan}}]{azaele2016statistical}%
  \BibitemOpen
  \bibfield  {author} {\bibinfo {author} {\bibfnamefont {S.}~\bibnamefont {Azaele}}, \bibinfo {author} {\bibfnamefont {S.}~\bibnamefont {Suweis}}, \bibinfo {author} {\bibfnamefont {J.}~\bibnamefont {Grilli}}, \bibinfo {author} {\bibfnamefont {I.}~\bibnamefont {Volkov}}, \bibinfo {author} {\bibfnamefont {J.~R.}\ \bibnamefont {Banavar}},\ and\ \bibinfo {author} {\bibfnamefont {A.}~\bibnamefont {Maritan}},\ }\href@noop {} {\bibfield  {journal} {\bibinfo  {journal} {Reviews of Modern Physics}\ }\textbf {\bibinfo {volume} {88}},\ \bibinfo {pages} {035003} (\bibinfo {year} {2016})}\BibitemShut {NoStop}%
\bibitem [{\citenamefont {Allesina}(2026)}]{allesina2026one}%
  \BibitemOpen
  \bibfield  {author} {\bibinfo {author} {\bibfnamefont {S.}~\bibnamefont {Allesina}},\ }\href@noop {} {\bibfield  {journal} {\bibinfo  {journal} {Annual Review of Ecology, Evolution, and Systematics}\ }\textbf {\bibinfo {volume} {57}} (\bibinfo {year} {2026})}\BibitemShut {NoStop}%
\bibitem [{\citenamefont {Cui}\ \emph {et~al.}(2021)\citenamefont {Cui}, \citenamefont {Marsland~III},\ and\ \citenamefont {Mehta}}]{cui2021diverse}%
  \BibitemOpen
  \bibfield  {author} {\bibinfo {author} {\bibfnamefont {W.}~\bibnamefont {Cui}}, \bibinfo {author} {\bibfnamefont {R.}~\bibnamefont {Marsland~III}},\ and\ \bibinfo {author} {\bibfnamefont {P.}~\bibnamefont {Mehta}},\ }\href@noop {} {\bibfield  {journal} {\bibinfo  {journal} {Physical Review E}\ }\textbf {\bibinfo {volume} {104}},\ \bibinfo {pages} {034416} (\bibinfo {year} {2021})}\BibitemShut {NoStop}%
\bibitem [{\citenamefont {Hatton}\ \emph {et~al.}(2024)\citenamefont {Hatton}, \citenamefont {Mazzarisi}, \citenamefont {Altieri},\ and\ \citenamefont {Smerlak}}]{hatton2024}%
  \BibitemOpen
  \bibfield  {author} {\bibinfo {author} {\bibfnamefont {I.~A.}\ \bibnamefont {Hatton}}, \bibinfo {author} {\bibfnamefont {O.}~\bibnamefont {Mazzarisi}}, \bibinfo {author} {\bibfnamefont {A.}~\bibnamefont {Altieri}},\ and\ \bibinfo {author} {\bibfnamefont {M.}~\bibnamefont {Smerlak}},\ }\href@noop {} {\bibfield  {journal} {\bibinfo  {journal} {Science}\ }\textbf {\bibinfo {volume} {383}},\ \bibinfo {pages} {eadg8488} (\bibinfo {year} {2024})}\BibitemShut {NoStop}%
\bibitem [{\citenamefont {Altieri}\ and\ \citenamefont {De~Monte}(2025)}]{altieri2025unveiling}%
  \BibitemOpen
  \bibfield  {author} {\bibinfo {author} {\bibfnamefont {A.}~\bibnamefont {Altieri}}\ and\ \bibinfo {author} {\bibfnamefont {S.}~\bibnamefont {De~Monte}},\ }\href@noop {} {\bibfield  {journal} {\bibinfo  {journal} {Europhysics Letters}\ }\textbf {\bibinfo {volume} {150}},\ \bibinfo {pages} {51002} (\bibinfo {year} {2025})}\BibitemShut {NoStop}%
\bibitem [{\citenamefont {Dinelli}\ \emph {et~al.}(2026)\citenamefont {Dinelli}, \citenamefont {Altieri},\ and\ \citenamefont {Tailleur}}]{dinelli2026random}%
  \BibitemOpen
  \bibfield  {author} {\bibinfo {author} {\bibfnamefont {A.}~\bibnamefont {Dinelli}}, \bibinfo {author} {\bibfnamefont {A.}~\bibnamefont {Altieri}},\ and\ \bibinfo {author} {\bibfnamefont {J.}~\bibnamefont {Tailleur}},\ }\href@noop {} {\bibfield  {journal} {\bibinfo  {journal} {Physical Review E}\ }\textbf {\bibinfo {volume} {114}},\ \bibinfo {pages} {014404} (\bibinfo {year} {2026})}\BibitemShut {NoStop}%
\bibitem [{\citenamefont {Bunin}(2017)}]{bunin2017ecological}%
  \BibitemOpen
  \bibfield  {author} {\bibinfo {author} {\bibfnamefont {G.}~\bibnamefont {Bunin}},\ }\href@noop {} {\bibfield  {journal} {\bibinfo  {journal} {Physical Review E}\ }\textbf {\bibinfo {volume} {95}},\ \bibinfo {pages} {042414} (\bibinfo {year} {2017})}\BibitemShut {NoStop}%
\bibitem [{\citenamefont {Biroli}\ \emph {et~al.}(2018)\citenamefont {Biroli}, \citenamefont {Bunin},\ and\ \citenamefont {Cammarota}}]{biroli2018marginally}%
  \BibitemOpen
  \bibfield  {author} {\bibinfo {author} {\bibfnamefont {G.}~\bibnamefont {Biroli}}, \bibinfo {author} {\bibfnamefont {G.}~\bibnamefont {Bunin}},\ and\ \bibinfo {author} {\bibfnamefont {C.}~\bibnamefont {Cammarota}},\ }\href@noop {} {\bibfield  {journal} {\bibinfo  {journal} {New Journal of Physics}\ }\textbf {\bibinfo {volume} {20}},\ \bibinfo {pages} {083051} (\bibinfo {year} {2018})}\BibitemShut {NoStop}%
\bibitem [{\citenamefont {Roy}\ \emph {et~al.}(2019)\citenamefont {Roy}, \citenamefont {Biroli}, \citenamefont {Bunin},\ and\ \citenamefont {Cammarota}}]{roy2019}%
  \BibitemOpen
  \bibfield  {author} {\bibinfo {author} {\bibfnamefont {F.}~\bibnamefont {Roy}}, \bibinfo {author} {\bibfnamefont {G.}~\bibnamefont {Biroli}}, \bibinfo {author} {\bibfnamefont {G.}~\bibnamefont {Bunin}},\ and\ \bibinfo {author} {\bibfnamefont {C.}~\bibnamefont {Cammarota}},\ }\href@noop {} {\bibfield  {journal} {\bibinfo  {journal} {Journal of Physics A: Mathematical and Theoretical}\ }\textbf {\bibinfo {volume} {52}},\ \bibinfo {pages} {484001} (\bibinfo {year} {2019})}\BibitemShut {NoStop}%
\bibitem [{\citenamefont {Galla}(2018)}]{galla2018dynamically}%
  \BibitemOpen
  \bibfield  {author} {\bibinfo {author} {\bibfnamefont {T.}~\bibnamefont {Galla}},\ }\href@noop {} {\bibfield  {journal} {\bibinfo  {journal} {Europhysics Letters}\ }\textbf {\bibinfo {volume} {123}},\ \bibinfo {pages} {48004} (\bibinfo {year} {2018})}\BibitemShut {NoStop}%
\bibitem [{\citenamefont {Altieri}\ \emph {et~al.}(2021)\citenamefont {Altieri}, \citenamefont {Roy}, \citenamefont {Cammarota},\ and\ \citenamefont {Biroli}}]{altieri2021properties}%
  \BibitemOpen
  \bibfield  {author} {\bibinfo {author} {\bibfnamefont {A.}~\bibnamefont {Altieri}}, \bibinfo {author} {\bibfnamefont {F.}~\bibnamefont {Roy}}, \bibinfo {author} {\bibfnamefont {C.}~\bibnamefont {Cammarota}},\ and\ \bibinfo {author} {\bibfnamefont {G.}~\bibnamefont {Biroli}},\ }\href@noop {} {\bibfield  {journal} {\bibinfo  {journal} {Physical Review Letters}\ }\textbf {\bibinfo {volume} {126}},\ \bibinfo {pages} {258301} (\bibinfo {year} {2021})}\BibitemShut {NoStop}%
\bibitem [{\citenamefont {Neri}\ and\ \citenamefont {Metz}(2016)}]{neri2016eigenvalue}%
  \BibitemOpen
  \bibfield  {author} {\bibinfo {author} {\bibfnamefont {I.}~\bibnamefont {Neri}}\ and\ \bibinfo {author} {\bibfnamefont {F.~L.}\ \bibnamefont {Metz}},\ }\href {https://doi.org/10.1103/PhysRevLett.117.224101} {\bibfield  {journal} {\bibinfo  {journal} {Physical Review Letters}\ }\textbf {\bibinfo {volume} {117}},\ \bibinfo {pages} {224101} (\bibinfo {year} {2016})}\BibitemShut {NoStop}%
\bibitem [{\citenamefont {Patil}\ \emph {et~al.}(2026)\citenamefont {Patil}, \citenamefont {Altieri},\ and\ \citenamefont {Aguirre-Lopez}}]{patil2026dynamical}%
  \BibitemOpen
  \bibfield  {author} {\bibinfo {author} {\bibfnamefont {N.}~\bibnamefont {Patil}}, \bibinfo {author} {\bibfnamefont {A.}~\bibnamefont {Altieri}},\ and\ \bibinfo {author} {\bibfnamefont {F.}~\bibnamefont {Aguirre-Lopez}},\ }\href@noop {} {\bibfield  {journal} {\bibinfo  {journal} {arXiv preprint arXiv:2605.21364}\ } (\bibinfo {year} {2026})}\BibitemShut {NoStop}%
\bibitem [{\citenamefont {Metz}\ \emph {et~al.}(2010)\citenamefont {Metz}, \citenamefont {Neri},\ and\ \citenamefont {Boll{\'e}}}]{metz2010localization}%
  \BibitemOpen
  \bibfield  {author} {\bibinfo {author} {\bibfnamefont {F.~L.}\ \bibnamefont {Metz}}, \bibinfo {author} {\bibfnamefont {I.}~\bibnamefont {Neri}},\ and\ \bibinfo {author} {\bibfnamefont {D.}~\bibnamefont {Boll{\'e}}},\ }\href@noop {} {\bibfield  {journal} {\bibinfo  {journal} {Physical Review E—Statistical, Nonlinear, and Soft Matter Physics}\ }\textbf {\bibinfo {volume} {82}},\ \bibinfo {pages} {031135} (\bibinfo {year} {2010})}\BibitemShut {NoStop}%
\bibitem [{\citenamefont {Silva}\ and\ \citenamefont {Metz}(2022)}]{silva2022analytic}%
  \BibitemOpen
  \bibfield  {author} {\bibinfo {author} {\bibfnamefont {J.~D.}\ \bibnamefont {Silva}}\ and\ \bibinfo {author} {\bibfnamefont {F.~L.}\ \bibnamefont {Metz}},\ }\href@noop {} {\bibfield  {journal} {\bibinfo  {journal} {Journal of Physics: Complexity}\ }\textbf {\bibinfo {volume} {3}},\ \bibinfo {pages} {045012} (\bibinfo {year} {2022})}\BibitemShut {NoStop}%
\bibitem [{\citenamefont {Di~Domenico}\ \emph {et~al.}(2024)\citenamefont {Di~Domenico}, \citenamefont {Valdano},\ and\ \citenamefont {Colizza}}]{di2024limited}%
  \BibitemOpen
  \bibfield  {author} {\bibinfo {author} {\bibfnamefont {L.}~\bibnamefont {Di~Domenico}}, \bibinfo {author} {\bibfnamefont {E.}~\bibnamefont {Valdano}},\ and\ \bibinfo {author} {\bibfnamefont {V.}~\bibnamefont {Colizza}},\ }\href@noop {} {\bibfield  {journal} {\bibinfo  {journal} {Physical Review Research}\ }\textbf {\bibinfo {volume} {6}},\ \bibinfo {pages} {023265} (\bibinfo {year} {2024})}\BibitemShut {NoStop}%
\bibitem [{\citenamefont {Palazzi}\ \emph {et~al.}(2026)\citenamefont {Palazzi}, \citenamefont {Altieri},\ and\ \citenamefont {Coste}}]{altiericostepalazzi_rmt}%
  \BibitemOpen
  \bibfield  {author} {\bibinfo {author} {\bibfnamefont {S.}~\bibnamefont {Palazzi}}, \bibinfo {author} {\bibfnamefont {A.}~\bibnamefont {Altieri}},\ and\ \bibinfo {author} {\bibfnamefont {S.}~\bibnamefont {Coste}}} (\bibinfo {year} {2026}),\ \bibinfo {note} {in preparation}\BibitemShut {NoStop}%
\bibitem [{Note1()}]{Note1}%
  \BibitemOpen
  \bibinfo {note} {Unless stated otherwise, limits are taken as $N\to \infty $ at fixed $\mu $ and $\sigma $; $f\simeq g$ means $f/g\to 1$, $f=\protect \mathcal {O}(g)$ means that $f/g$ remains bounded and nonzero, and $\protect \overset {\protect \mathrm {d}}{=}$ denotes equality in distribution.}\BibitemShut {Stop}%
\bibitem [{\citenamefont {Potters}\ and\ \citenamefont {Bouchaud}(2020)}]{potters2020first}%
  \BibitemOpen
  \bibfield  {author} {\bibinfo {author} {\bibfnamefont {M.}~\bibnamefont {Potters}}\ and\ \bibinfo {author} {\bibfnamefont {J.-P.}\ \bibnamefont {Bouchaud}},\ }\href@noop {} {\emph {\bibinfo {title} {A first course in random matrix theory: for physicists, engineers and data scientists}}}\ (\bibinfo  {publisher} {Cambridge University Press},\ \bibinfo {year} {2020})\BibitemShut {NoStop}%
\bibitem [{\citenamefont {Jung}(2018)}]{jung2018levy}%
  \BibitemOpen
  \bibfield  {author} {\bibinfo {author} {\bibfnamefont {P.}~\bibnamefont {Jung}},\ }\href@noop {} {\bibfield  {journal} {\bibinfo  {journal} {Transactions of the American Mathematical Society}\ }\textbf {\bibinfo {volume} {370}},\ \bibinfo {pages} {641} (\bibinfo {year} {2018})}\BibitemShut {NoStop}%
\bibitem [{\citenamefont {Sapiezynski}\ \emph {et~al.}(2019)\citenamefont {Sapiezynski}, \citenamefont {Stopczynski}, \citenamefont {Lassen},\ and\ \citenamefont {Lehmann}}]{sapiezynski2019interaction}%
  \BibitemOpen
  \bibfield  {author} {\bibinfo {author} {\bibfnamefont {P.}~\bibnamefont {Sapiezynski}}, \bibinfo {author} {\bibfnamefont {A.}~\bibnamefont {Stopczynski}}, \bibinfo {author} {\bibfnamefont {D.~D.}\ \bibnamefont {Lassen}},\ and\ \bibinfo {author} {\bibfnamefont {S.}~\bibnamefont {Lehmann}},\ }\href@noop {} {\bibfield  {journal} {\bibinfo  {journal} {Scientific Data}\ }\textbf {\bibinfo {volume} {6}},\ \bibinfo {pages} {315} (\bibinfo {year} {2019})}\BibitemShut {NoStop}%
\bibitem [{\citenamefont {Ganguly}\ \emph {et~al.}(2024)\citenamefont {Ganguly}, \citenamefont {Hiesmayr},\ and\ \citenamefont {Nam}}]{ganguly2024spectral}%
  \BibitemOpen
  \bibfield  {author} {\bibinfo {author} {\bibfnamefont {S.}~\bibnamefont {Ganguly}}, \bibinfo {author} {\bibfnamefont {E.}~\bibnamefont {Hiesmayr}},\ and\ \bibinfo {author} {\bibfnamefont {K.}~\bibnamefont {Nam}},\ }\href@noop {} {\bibfield  {journal} {\bibinfo  {journal} {Journal of the London Mathematical Society}\ }\textbf {\bibinfo {volume} {110}},\ \bibinfo {pages} {e12954} (\bibinfo {year} {2024})}\BibitemShut {NoStop}%
\bibitem [{\citenamefont {Edwards}\ and\ \citenamefont {Jones}(1976)}]{edwards1976eigenvalue}%
  \BibitemOpen
  \bibfield  {author} {\bibinfo {author} {\bibfnamefont {S.~F.}\ \bibnamefont {Edwards}}\ and\ \bibinfo {author} {\bibfnamefont {R.~C.}\ \bibnamefont {Jones}},\ }\href@noop {} {\bibfield  {journal} {\bibinfo  {journal} {Journal of Physics A: Mathematical and General}\ }\textbf {\bibinfo {volume} {9}},\ \bibinfo {pages} {1595} (\bibinfo {year} {1976})}\BibitemShut {NoStop}%
\bibitem [{\citenamefont {Baik}\ \emph {et~al.}(2005)\citenamefont {Baik}, \citenamefont {Ben~Arous},\ and\ \citenamefont {P{\'e}ch{\'e}}}]{baik2005phase}%
  \BibitemOpen
  \bibfield  {author} {\bibinfo {author} {\bibfnamefont {J.}~\bibnamefont {Baik}}, \bibinfo {author} {\bibfnamefont {G.}~\bibnamefont {Ben~Arous}},\ and\ \bibinfo {author} {\bibfnamefont {S.}~\bibnamefont {P{\'e}ch{\'e}}},\ }\href@noop {} {\bibfield  {journal} {\bibinfo  {journal} {The Annals of Probability}\ }\textbf {\bibinfo {volume} {33}},\ \bibinfo {pages} {1643} (\bibinfo {year} {2005})}\BibitemShut {NoStop}%
\bibitem [{\citenamefont {Bordenave}\ \emph {et~al.}(2023)\citenamefont {Bordenave}, \citenamefont {Coste},\ and\ \citenamefont {Nadakuditi}}]{bordenave2023detection}%
  \BibitemOpen
  \bibfield  {author} {\bibinfo {author} {\bibfnamefont {C.}~\bibnamefont {Bordenave}}, \bibinfo {author} {\bibfnamefont {S.}~\bibnamefont {Coste}},\ and\ \bibinfo {author} {\bibfnamefont {R.~R.}\ \bibnamefont {Nadakuditi}},\ }\href@noop {} {\bibfield  {journal} {\bibinfo  {journal} {Foundations of Computational Mathematics}\ }\textbf {\bibinfo {volume} {23}},\ \bibinfo {pages} {1619} (\bibinfo {year} {2023})}\BibitemShut {NoStop}%
\bibitem [{\citenamefont {Ros}\ \emph {et~al.}(2023)\citenamefont {Ros}, \citenamefont {Roy}, \citenamefont {Biroli}, \citenamefont {Bunin},\ and\ \citenamefont {Turner}}]{ros2023generalized}%
  \BibitemOpen
  \bibfield  {author} {\bibinfo {author} {\bibfnamefont {V.}~\bibnamefont {Ros}}, \bibinfo {author} {\bibfnamefont {F.}~\bibnamefont {Roy}}, \bibinfo {author} {\bibfnamefont {G.}~\bibnamefont {Biroli}}, \bibinfo {author} {\bibfnamefont {G.}~\bibnamefont {Bunin}},\ and\ \bibinfo {author} {\bibfnamefont {A.~M.}\ \bibnamefont {Turner}},\ }\href@noop {} {\bibfield  {journal} {\bibinfo  {journal} {Physical Review Letters}\ }\textbf {\bibinfo {volume} {130}},\ \bibinfo {pages} {257401} (\bibinfo {year} {2023})}\BibitemShut {NoStop}%
\bibitem [{\citenamefont {Patro}\ \emph {et~al.}(2025)\citenamefont {Patro}, \citenamefont {Taylor},\ and\ \citenamefont {Goyal}}]{patro-goyal2025}%
  \BibitemOpen
  \bibfield  {author} {\bibinfo {author} {\bibfnamefont {N.~K.}\ \bibnamefont {Patro}}, \bibinfo {author} {\bibfnamefont {W.}~\bibnamefont {Taylor}},\ and\ \bibinfo {author} {\bibfnamefont {A.}~\bibnamefont {Goyal}},\ }\href@noop {} {\bibfield  {journal} {\bibinfo  {journal} {bioRxiv}\ ,\ \bibinfo {pages} {2025}} (\bibinfo {year} {2025})}\BibitemShut {NoStop}%
\bibitem [{\citenamefont {Altieri}\ \emph {et~al.}(2020)\citenamefont {Altieri}, \citenamefont {Biroli},\ and\ \citenamefont {Cammarota}}]{altieri2020dynamical}%
  \BibitemOpen
  \bibfield  {author} {\bibinfo {author} {\bibfnamefont {A.}~\bibnamefont {Altieri}}, \bibinfo {author} {\bibfnamefont {G.}~\bibnamefont {Biroli}},\ and\ \bibinfo {author} {\bibfnamefont {C.}~\bibnamefont {Cammarota}},\ }\href@noop {} {\bibfield  {journal} {\bibinfo  {journal} {Journal of Physics A: Mathematical and Theoretical}\ }\textbf {\bibinfo {volume} {53}},\ \bibinfo {pages} {375006} (\bibinfo {year} {2020})}\BibitemShut {NoStop}%
\bibitem [{\citenamefont {Cugliandolo}(2023)}]{cugliandolo2023recent}%
  \BibitemOpen
  \bibfield  {author} {\bibinfo {author} {\bibfnamefont {L.~F.}\ \bibnamefont {Cugliandolo}},\ }\href@noop {} {\bibfield  {journal} {\bibinfo  {journal} {Annual Review of Condensed Matter Physics}\ }\textbf {\bibinfo {volume} {15}} (\bibinfo {year} {2023})}\BibitemShut {NoStop}%
\bibitem [{\citenamefont {M{\'e}zard}\ \emph {et~al.}(1987)\citenamefont {M{\'e}zard}, \citenamefont {Parisi},\ and\ \citenamefont {Virasoro}}]{mezard1987spin}%
  \BibitemOpen
  \bibfield  {author} {\bibinfo {author} {\bibfnamefont {M.}~\bibnamefont {M{\'e}zard}}, \bibinfo {author} {\bibfnamefont {G.}~\bibnamefont {Parisi}},\ and\ \bibinfo {author} {\bibfnamefont {M.~A.}\ \bibnamefont {Virasoro}},\ }\href@noop {} {\emph {\bibinfo {title} {Spin glass theory and beyond: An Introduction to the Replica Method and Its Applications}}},\ Vol.~\bibinfo {volume} {9}\ (\bibinfo  {publisher} {World Scientific Publishing Company},\ \bibinfo {year} {1987})\BibitemShut {NoStop}%
\bibitem [{\citenamefont {M{\'e}zard}\ and\ \citenamefont {Parisi}(2001)}]{mezard2001bethe}%
  \BibitemOpen
  \bibfield  {author} {\bibinfo {author} {\bibfnamefont {M.}~\bibnamefont {M{\'e}zard}}\ and\ \bibinfo {author} {\bibfnamefont {G.}~\bibnamefont {Parisi}},\ }\href@noop {} {\bibfield  {journal} {\bibinfo  {journal} {The European Physical Journal B-Condensed Matter and Complex Systems}\ }\textbf {\bibinfo {volume} {20}},\ \bibinfo {pages} {217} (\bibinfo {year} {2001})}\BibitemShut {NoStop}%
\bibitem [{\citenamefont {Garcia~Lorenzana}\ \emph {et~al.}(2024)\citenamefont {Garcia~Lorenzana}, \citenamefont {Altieri},\ and\ \citenamefont {Biroli}}]{garcia2024interactions}%
  \BibitemOpen
  \bibfield  {author} {\bibinfo {author} {\bibfnamefont {G.}~\bibnamefont {Garcia~Lorenzana}}, \bibinfo {author} {\bibfnamefont {A.}~\bibnamefont {Altieri}},\ and\ \bibinfo {author} {\bibfnamefont {G.}~\bibnamefont {Biroli}},\ }\href@noop {} {\bibfield  {journal} {\bibinfo  {journal} {PRX Life}\ }\textbf {\bibinfo {volume} {2}},\ \bibinfo {pages} {013014} (\bibinfo {year} {2024})}\BibitemShut {NoStop}%
\bibitem [{\citenamefont {Henderson}\ and\ \citenamefont {Tiffeau-Mayer}(2026)}]{henderson2026fluctuating}%
  \BibitemOpen
  \bibfield  {author} {\bibinfo {author} {\bibfnamefont {J.~F.}\ \bibnamefont {Henderson}}\ and\ \bibinfo {author} {\bibfnamefont {A.}~\bibnamefont {Tiffeau-Mayer}},\ }\href@noop {} {\bibfield  {journal} {\bibinfo  {journal} {Physical Review E}\ }\textbf {\bibinfo {volume} {114}},\ \bibinfo {pages} {L062402} (\bibinfo {year} {2026})}\BibitemShut {NoStop}%
\bibitem [{\citenamefont {F{\'e}ral}\ and\ \citenamefont {P{\'e}ch{\'e}}(2007)}]{feral2007largest}%
  \BibitemOpen
  \bibfield  {author} {\bibinfo {author} {\bibfnamefont {D.}~\bibnamefont {F{\'e}ral}}\ and\ \bibinfo {author} {\bibfnamefont {S.}~\bibnamefont {P{\'e}ch{\'e}}},\ }\href@noop {} {\bibfield  {journal} {\bibinfo  {journal} {Communications in mathematical physics}\ }\textbf {\bibinfo {volume} {272}},\ \bibinfo {pages} {185} (\bibinfo {year} {2007})}\BibitemShut {NoStop}%
\bibitem [{\citenamefont {Metz}\ and\ \citenamefont {Silva}(2020)}]{metz2020spectral}%
  \BibitemOpen
  \bibfield  {author} {\bibinfo {author} {\bibfnamefont {F.~L.}\ \bibnamefont {Metz}}\ and\ \bibinfo {author} {\bibfnamefont {J.~D.}\ \bibnamefont {Silva}},\ }\href@noop {} {\bibfield  {journal} {\bibinfo  {journal} {Physical Review Research}\ }\textbf {\bibinfo {volume} {2}},\ \bibinfo {pages} {043116} (\bibinfo {year} {2020})}\BibitemShut {NoStop}%
\bibitem [{\citenamefont {Livan}\ \emph {et~al.}(2018)\citenamefont {Livan}, \citenamefont {Novaes},\ and\ \citenamefont {Vivo}}]{livan2018introduction}%
  \BibitemOpen
  \bibfield  {author} {\bibinfo {author} {\bibfnamefont {G.}~\bibnamefont {Livan}}, \bibinfo {author} {\bibfnamefont {M.}~\bibnamefont {Novaes}},\ and\ \bibinfo {author} {\bibfnamefont {P.}~\bibnamefont {Vivo}},\ }\href@noop {} {\bibfield  {journal} {\bibinfo  {journal} {Monograph Award}\ }\textbf {\bibinfo {volume} {63}},\ \bibinfo {pages} {914} (\bibinfo {year} {2018})}\BibitemShut {NoStop}%
\end{thebibliography}%

\newpage

\appendix

\clearpage
 \section{Appendix}

 \subsection{A. Endemic threshold from RMT}

The stability of the disease-free state $I^*=0$ follows from the Hessian of the Lyapunov function~\eqref{eq:lyapunov}, which at $I^*=0$ gives $\partial^2\mathcal{L}/\partial I_k\partial I_l = \gamma\,\delta_{kl} - \beta_{kl}$. The fixed point is stable if and only if $\gamma > \lambda_{\max}(\beta)$.
To predict $\lambda_{\max}$, we decompose $\beta = H + \mu u u^\top$, where $H$ is the centred matrix, $H_{kj}=\beta_{kj}-\mu/N$, and $u = N^{-1/2} \mathbf{1}$. The rank-one perturbation generates a BBP outlier eigenvalue~\cite{baik2005phase,feral2007largest}, 
\begin{equation}
    \lambda_{\mathrm{out}} = \mu + \Sigma(1/\mu),
    \label{eq:bbp}
\end{equation}
where $\Sigma$ is the self-energy of $H$, computed diagrammatically in the SM. This prediction holds as long as no entry of $\beta$ exceeds $\mu$. Beyond this crossover, $\lambda_{\max}$ is set by the largest entry $s_N = \max_{k<j}\beta_{kj}$, which is proved in the SM to satisfy $s_N\simeq a\ln N$ (with $a=\sigma^2/\mu$ for Gamma and $a=2\sigma^2/\mu$ for inverse Gaussian entries), with Gumbel fluctuations $\mathcal{O}(1)$, hence
\begin{equation}
    \lambda_{\max}(\beta) \approx s_N + \Sigma(1/s_N).
    \label{eq:evs}
\end{equation}
These two regimes and the crossover are illustrated in Fig.~\ref{fig:spectrum}.  Notably, the crossover from the sparse-like regime to the Wigner one can be quantified through the kurtosis of the eigenvalue distribution, as done in Ref. \cite{metz2020spectral} for random networks.

In the Wigner regime, $\lambda_{\max}$ is predicted by BBP theory~\cite{potters2020first} via the resolvent of the centred matrix $H$, defined by $g(z) = N^{-1}\,\mathbb{E}\,\mathrm{Tr}\,(z-H)^{-1}$. Within a mean-field approximation, i.e., by replacing the site-dependent resolvent by its average and neglecting site-to-site fluctuations, $g(z)$ satisfies the Dyson equation:
\begin{equation}\label{eq:dyson}
    g(z) = \frac{1}{z-\Sigma\left(g(z)\right)}\,,
\end{equation}
where the self-energy $\Sigma(g)$ is computed by diagrammatic theory and eventually reads:
\begin{equation}
    \Sigma(g)=\!\sum_{m\ge1}N C_{2m}\,g^{2m-1},\quad \!\! N C_n=\int_0^\infty \!\alpha^{n}\,\nu(\mathrm{d}\alpha)\,,
\end{equation}
with $\nu$ the measure of Eq. \eqref{eq:couplings_strength}. See the SM for more technical details. 

For infection rates with exponential tails, such as the Gamma and the inverse Gaussian, $N C_{2m}$ grows like $(2m-1)!$, so the series diverges for every $g\neq0$ and is only asymptotic as $g\to0$. Since $N C_{2m}$ are the moments of $\nu$, the geometric series can be summed under the integral, which gives the Borel sum
\begin{equation}\label{eq:self_energy}
    \Sigma(g)=g\int_0^\infty \nu(\mathrm{d}\alpha)\,\frac{\alpha^2}{1-\alpha^2g^2}\,,\qquad \operatorname{Im}g\neq0\,.
\end{equation}

The support of the density follows from the analytic structure of $\Sigma$. The density $\rho(\lambda)$ vanishes only if $g$ is real, which requires a real $g$ such that $\lambda=1/g+\Sigma(g)$ with $\Sigma(g)$ real. At variance with the Wigner matrix case, for which a real solution of the last equation exists for $|\lambda|>2\sigma$, in our models no real solution exists for any real $\lambda$.

Considering the mean $\mu$ as a rank-one perturbation of $H$, $\beta=H+\mu\,uu^{\top}$ with $u=N^{-1/2}(1,\dots,1)$, we can find an expression for the outlier eigenvalue. An eigenvalue $\lambda$ of $\beta$ satisfies
\begin{equation}
    1=\mu\,u^{\top}(\lambda-H)^{-1}u\approx\mu\,g(\lambda)\,,
\end{equation}
where the last step is within the same approximation.
Inverting Eq. \eqref{eq:dyson} at $g=1/\mu$ gives
\begin{equation}
    \lambda_{\mathrm{out}}=\mu+\Sigma(1/\mu)\,,
\end{equation}
where $\Sigma(1/\mu)$ is the principal value, since the integrand has its pole at $\alpha=\mu$. From this, one can recover the standard BBP transition in the Wigner universality class \cite{livan2018introduction, potters2020first}.

The outlier $\lambda_{\mathrm{out}}$ is the largest eigenvalue as long as no entry of $\beta$ exceeds $\mu$. Beyond this point the largest eigenvalue is directly given by the largest entry of $\beta$, $s_N=\max_{k<j}\beta_{kj}$.  This entry is a rank-two perturbation $s_N$ of the rest of the matrix, with eigenvalues $\pm s_N$, and the argument above still applies with $s_N$ instead of $\mu$, which gives $\lambda_{\max}(\beta)\approx s_N+\Sigma(1/s_N)$. When the entries are Gamma or inverse Gaussian distributed, the SM shows that $s_N = a\ln N - b\ln\ln N + c\,G_N$, where $a,b,c$ are non-universal constants depending on the distribution of the entries ($a=b=c=\sigma^2/\mu$ for Gamma entries), and $G_N$ converges in law to a Gumbel variable whose location also depends on the distribution. The leading order of $\lambda_{\max}$ is thus given by $\lambda_{\max} \simeq a \ln N$. 
 
 \subsection{B. The shift from DMFT}
Starting from the dynamics of the infection probabilities, $\dot I_k=(1-I_k)\big[\sum_j\beta_{kj}I_j-h_k\big]-\gamma I_k$, in which $h_k$ is an external field, we write the dynamical generating functional in the Martin--Siggia--Rose formalism \cite{roy2019, altieri2020dynamical, cugliandolo2023recent, galla2018dynamically}, with response fields $\hat I_k$ conjugate to $I_k$. The infection rates enter this functional only through the factor $\exp(-i\sum_{k,j}\beta_{kj}X_{kj})$, with $X_{kj}=\int\mathrm{d}t\,\hat I_k(t)\,I_j(t)$, so that the average over the disorder can be performed explicitly. Since the entries $\beta_{kj}=\beta_{jk}$ with $j<k$ are independent, each pair contributes to the average through the combination $X_{kj}+X_{jk}$, and it gives
\begin{multline}\label{eq:dmft_average}
\E [Z]=\int\mathcal{D}[I,\hat I]\,e^{L[I,\hat I]}\exp\Big\{\frac{1}{2N}\sum_{j,k}F\big(X_{jk}+X_{kj}\big)\Big\}\,,\\ F(z)\!=\!\!\lim_{N\to\infty}N\ln\E\,e^{-i\beta z}=\!\!\int_0^\infty\!\!\!\nu(\mathrm{d}\alpha)\,\big(e^{-iz\alpha}-1\big)\,,
\end{multline}
where $L$ collects the terms of the exponent that do not depend on $\beta$, $F$ is the cumulant generating function of a single infection rate rescaled by $N$, and $\nu$ is the measure of Eq. \eqref{eq:couplings_strength}. The expansion $F(z)=\sum_{r\ge1}b_rz^r$, with $b_r=(-i)^r\int\alpha^r\nu(\mathrm{d}\alpha)/r!$, applied to $z=X_{jk}+X_{kj}$ contains through the binomial formula the products $\hat I_k^{\,n}I_k^{\,m}\,\hat I_j^{\,m}I_j^{\,n}$ with $n+m=r$, each with the coefficient $b_{n+m}\binom{n+m}{n}$, so that the exponent depends on the trajectories only through the order parameters
\begin{equation}
    A_{n,m}(t_{1:n};t'_{1:m})=\frac{1}{N}\sum_k\prod_{l=1}^n\hat I_k(t_l)\prod_{p=1}^mI_k(t'_p)\,,
\end{equation}
with $n,m\ge0$ and $n+m\ge1$. The sum $X_{jk}+X_{kj}$ appearing in the argument of $F$ is due to the symmetry of the matrix $\beta$, and it couples the response fields of one site to the infected probabilities of the other, generating order parameters with both $n$ and $m$ nonzero. For independent $\beta_{kj}$ and $\beta_{jk}$ the average factorizes into terms that depend on $X_{kj}$ alone, and the exponent contains only the products $A_{n,0}A_{0,n}$.

Since the exponent is extensive, the functional integral is dominated by its saddle point with respect to the $A_{n,m}$, which decouples the sites and leaves a single-site process, given in Eq. \eqref{eq:single_site} with a self-consistent noise defined by
\begin{widetext}
\begin{equation}\label{eq:dmft_noise}
 \big\langle\xi(t_1)\cdots\xi(t_n)\big\rangle_{C}=\frac{n!}{(-i)^n}\sum_{m\ge0}b_{n+m}\binom{n+m}{n}\int\mathrm{d}t'_{1:m}\,A_{m,n}(t'_{1:m};t_{1:n})\prod_{p=1}^mI(t'_p)\,,
\end{equation}
\end{widetext}
in which the cumulants are conditioned on the trajectory $I$ of the site on which the noise acts. The terms with $m=0$ contain only the population averages $A_{0,n}$, which are multi-time moments of $I$ and do not involve the site on which the noise acts, while those with $m\ge1$ contain the infected probability $I(t'_p)$ of the site itself, multiplied by the order parameters $A_{m,n}$, which contain $m$ response fields. The latter are generated by the symmetry of $\beta$, since the same coupling transmits the infection from the site to a neighbor and back,  and they are absent in the non-symmetric ensemble.

\subsection{C. Convergence to the fixed point}

\begin{figure}[h]
    \centering  \includegraphics[scale=0.88]{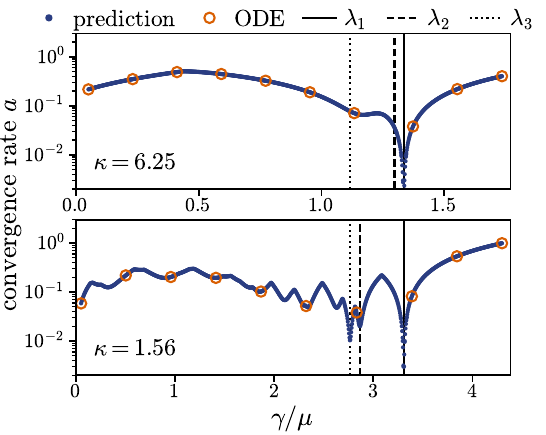}
    \caption{Convergence rate $a$ to the fixed point as a function of the recovery rate $\gamma$, for one symmetric Gamma matrix, $N=1000$, $\mu=1$ and $\kappa=6.25$ (top) and $1.56$ (bottom). Dots: rate predicted by Eq. \eqref{eq:rate}. Circles: rate measured on the equations of motion. Vertical lines: the three largest eigenvalues of $\beta$, $\lambda_1=\lambda_{\max}$ (solid), $\lambda_2$ (dashed) and $\lambda_3$ (dotted). 
    }
    \label{fig:rate}
\end{figure}

For symmetric $\beta$, the dynamics is a gradient flow 
\begin{equation}\dot{I}_k = -(1-I_k)\,\partial\mathcal{L}/\partial I_k
\end{equation}
so that we can introduce a Lyapunov function $\dot{\mathcal{L}} = -\sum_k (1-I_k)(\partial_k\mathcal{L})^2 
\leq 0$. In other words, every trajectory converges to the unique fixed point $I^*$, with no oscillations, chaos, or metastable states. The 
convergence is exponential away from the threshold, with rate
\begin{equation}
    a = \lambda_{\min}\!\left(D^{1/2}
    \!\left[\mathrm{diag}\!\left(\frac{\gamma}{(1-I_k^*)^2}
    \right)-\beta\right]\!D^{1/2}\right),
    \label{eq:rate}
\end{equation}
where $D = \mathrm{diag}(1-I_k^*)$. The rate $a$ vanishes at the epidemic threshold $\gamma = \lambda_{\max}(\beta)$
and is positive elsewhere, reflecting the global stability guaranteed by the Lyapunov function.
The dependence of $a$ on $\gamma$ encodes the spectral structure of $\beta$ in a physically transparent way, as illustrated in Fig.~\ref{fig:rate}.

At weak disorder, the leading eigenvector is delocalized, and $a(\gamma)$ has a single zero at $\lambda_{\max}$: relaxation is a collective process involving the whole population. 

Conversely, at strong disorder, the largest eigenvalues of $\beta$ are associated with eigenvectors localized on a few strongly coupled pairs. A pair joined by a bond of strength $\alpha$ relaxes, in isolation, at rate $|\gamma - \alpha|$, so that $a(\gamma)$ develops additional minima as $\gamma$ crosses $\lambda_2, \lambda_3, \ldots$, where $\lambda_1=\lambda_{\max}\ge\lambda_2\ge\lambda_3\ge\ldots$ are the ordered eigenvalues of $\beta$: the slowest mode is set by whichever group is closest to its own threshold. Away from the epidemic threshold, convergence to the stationary state is therefore controlled by a small group of individuals rather than by the whole population.

\end{document}